\documentclass{midl}

\usepackage{booktabs,array,pgfplots}
\usepackage{siunitx}
\DeclareSIUnit{\ppm}{ppm}
\DeclareSIUnit{\molar}{M}
\usetikzlibrary{arrows.meta,positioning}
\pgfplotsset{compat=1.17}
\hypersetup{hypertexnames=false}

\jmlrvolume{-- Under Review}
\jmlryear{2027}
\jmlrworkshop{Full Paper -- MIDL 2027 submission}
\editors{Under Review for MIDL 2027}

\newcommand{\ci}[2]{\ensuremath{[#1,#2]}}

\title[Region-constrained augmentation for MEGA-PRESS]{Quantifier-Aware Evaluation of Region-Constrained Sim-to-Real Augmentation for MEGA-PRESS GABA}

\midlauthor{
  \Name{Jiayu Xu\nametag{$^{1}$}} \Email{xuj79@cardiff.ac.uk}\\
  \Name{Zien Ma\nametag{$^{1}$}} \Email{MaZ17@cardiff.ac.uk}\\
  \Name{Yuanzhi He\nametag{$^{1}$}} \Email{HeY65@cardiff.ac.uk}\\
  \Name{S. M. Shermer\nametag{$^{2}$}} \Email{s.m.shermer@gmail.com}\\
  \Name{Akihiro Sugimoto\nametag{$^{3}$}} \Email{sugimoto@nii.ac.jp}\\
  \Name{Frank C.\ Langbein\nametag{$^{1}$}} \Email{frank@langbein.org}\\
  \addr $^{1}$ School of Computational and Mathematical Sciences, Cardiff University, Cardiff, CF24 4AG, United Kingdom\\
  \addr $^{2}$ Faculty of Science and Engineering, Swansea University, Swansea, SA2 8PP, United Kingdom\\
  \addr $^{3}$ National Institute of Informatics, National Center of Sciences, 2-1-2 Hitotsubashi, Chiyoda-ku, Tokyo 101-8430, Japan
}

\begin{document}
\maketitle
\makeatletter
\gdef\@shortauthor{Xu et al.}
\makeatother

\begin{abstract}
  Simulation-trained magnetic resonance spectroscopy (MRS) quantifiers often struggle to generalize to acquired spectra, limiting the accuracy of metabolite quantification. To augment labeled MEGA-PRESS simulations, we drew donors from $438$ phased in vivo Big GABA spectral pairs and used direct transfer (Paste) or a cycle-consistent generative adversarial network (CycleGAN). The two methods shared donor texture within reference windows and constructed the outer band differently. We also generated difference spectra conditioned on CycleGAN-augmented edit-OFF (OFF). We evaluated an adapted convolutional quantifier (FCNN) and a fully connected autoencoder-quantifier (CAEQ) on $144$ phantom acquisitions with known concentrations. We measured the slope of predicted versus prepared relative $\gamma$-aminobutyric acid (GABA) concentrations (ideal slope $=1$) and the mean absolute error (MAE). With $10{,}000$ simulations, matched training divisors, and identical phantom inputs, OFF-only CycleGAN increased the FCNN slope from $0.452$ to $0.533$ (paired change $+0.081$, \qty{95}{\percent} CI \ci{0.049}{0.114}) and lowered MAE from $0.197$ to $0.155$ (paired change $-0.042$, \ci{-0.060}{-0.027}) relative to simulation-only training. CycleGAN also gave a higher slope and lower MAE than Paste. For CAEQ, CycleGAN with the simulated difference spectrum lowered MAE from $0.139$ to $0.115$, with an uncertain slope gain. In a selected follow-up on the same phantoms using the $100{,}000$-simulation set, OFF-guided difference generation increased the FCNN slope from $0.473$ to $0.713$ and lowered MAE from $0.206$ to $0.119$ relative to matched simulation-only training. OFF-guided generation showed no clear gain for CAEQ at either simulation count under matched divisors. Under an alternative protocol on the same phantoms, it lowered MAE by about \qty{30}{\percent} for both quantifiers relative to their simulation baselines. After projected-label correction, most of the FCNN OFF-only MAE gain remained, but the slope gain was uncertain. These results support region-constrained and edit-state-aware augmentation with unlabeled in vivo spectra for sim-to-real transfer in relative GABA quantification on MEGA-PRESS phantoms.
\end{abstract}

\begin{keywords}
  magnetic resonance spectroscopy, MEGA-PRESS, GABA, simulation-to-real, data augmentation
\end{keywords}

\section{Introduction}

Proton magnetic resonance spectroscopy (MRS) estimates metabolite concentrations non-invasively in a selected voxel. $\gamma$-Aminobutyric acid (GABA), a major inhibitory neurotransmitter, is studied in neurological and psychiatric disorders. Scanner and site variability complicate its quantification~\citep{mikkelsen2017}.

MEGA-PRESS, a GABA-editing variant of point-resolved spectroscopy, interleaves edit-ON (ON) and edit-OFF (OFF) spectra~\citep{mescher1998}. Subtracting OFF from ON suppresses much of the overlapping creatine signal and reveals edited GABA in the difference spectrum (DIFF).

Supervised MRS quantifiers commonly train on labeled simulations~\citep{chandler2019,hatami2018,lee2019,rizzo2023,wu2026}, since in vivo spectra generally lack reference concentrations and phantoms are costly to prepare and acquire~\citep{jenkins2021,ourbaseline2026}. In a companion MEGA-PRESS benchmark, mean absolute error (MAE) for GABA was $20$--$36$ times as high on phantoms as on composition-matched simulations, after averaging over five checkpoints per network. Matching linewidth in simulation reproduced at most \qty{46}{\percent} of the gap~\citep{ourbaseline2026}.

MRS-Sim models baselines and residual water~\citep{lamaster2025}, and \citet{chen2026} learned backgrounds from measured spectra for short-echo-time MRS. Adversarial refinement and cycle-consistent domain adaptation have been studied in computer vision~\citep{shrivastava2017,hoffman2018}, and adversarial networks have generated synthetic MR spectroscopic imaging data~\citep{maruyama2025}. In GABA-edited MRS, generating additional transients improved spectral quality metrics, with mixed effects on fitted metabolite amplitudes~\citep{vandesande2026}. How to use MEGA-PRESS spectral regions and edit-state relationships for downstream GABA quantification remains open.

We augment MEGA-PRESS simulations with texture from unlabeled in vivo spectra inside reference windows containing the dominant metabolite signals. We generate the outer band with CycleGAN~\citep{zhu2017} and use direct donor transfer (Paste) as the control. Shared within-window texture isolates the difference in outer-band construction. Outer-band controls include Gaussian noise, Smooth baseline, Residual, and shuffled CycleGAN.

With augmented OFF fixed, we retain simulated ON or reconstruct ON from simulated or generated DIFF (Equation~\eqref{eq:on-reconstruction}). The fixed-OFF comparison tests the added value of conditioning DIFF generation on augmented OFF.

We assess two quantifiers on $144$ phantom acquisitions with known concentrations, using matched scaling and identical inputs. We report GABA MAE and the slope of predicted versus prepared relative GABA, which captures linear compression or expansion. OFF-guided DIFF improves both measures for FCNN, while CycleGAN-simDIFF lowers CAEQ MAE.

\section{Methods}

Figure~\ref{fig:overview} summarizes the training and evaluation design.

\subsection{Data and quantification task}

MEGA-PRESS ON pulses target GABA near \qty{1.9}{\ppm}, which is coupled to the signal near \qty{3.0}{\ppm} that overlaps creatine (Cr)~\citep{mescher1998}. OFF provides the subtraction reference.

The core set contains $10{,}000$ public MEGA-PRESS simulations from the free induction decay appliance (FID-A) at \qty{3}{\tesla}, echo time (TE) \qty{68}{\milli\second}, and \qty{2}{\hertz} basis linewidth~\citep{simpson2017}. A Sobol sequence samples concentrations of Cr, GABA, glutamine (Gln), glutamate (Glu), and N-acetylaspartate (NAA). Each row contains complex OFF and ON. Follow-ups vary set size and linewidth.

A donor is a measured OFF/ON pair. The Big GABA pool contains $225$ GABA+ pairs at TE \qty{68}{\milli\second}~\citep{mikkelsen2017} and $213$ macromolecule-suppressed pairs at TE \qty{80}{\milli\second}~\citep{mikkelsen2019}. Following Osprey reconstruction~\citep{oeltzschner2020}, we estimated one phase rotation from the OFF Cr and NAA singlets and applied it to both spectra.

The Swansea benchmark contains $144$ acquisitions of $112$ gel objects or liquid concentration states in $14$ series from ten experiments~\citep{jenkins2021,ourbaseline2026}. Most series vary GABA while holding the other metabolites fixed. Series E4a--d and E9a/b include rescans and are grouped as E4 and E9 (Appendix~\ref{sec:statistics} lists the phantom series, donor quality criteria, and data splits).

All scans used a \qty{3}{\tesla} Siemens MAGNETOM Skyra at TE \qty{68}{\milli\second}. As for simulations, time signals were zero-filled and Fourier-transformed, then exported to $2{,}048$ bins over \qtyrange{1.0}{4.5}{\ppm}. Prepared GABA ranged from \qtyrange[range-phrase={ to }]{0}{14.98}{\milli\molar}. For evaluation, we divide each prediction and reference vector by its own maximum. The constant predictor uses componentwise median normalized concentrations from the other experiments, rescaled to a maximum of one. Its experiment-weighted five-metabolite and GABA MAEs are $0.111$ and $0.237$.

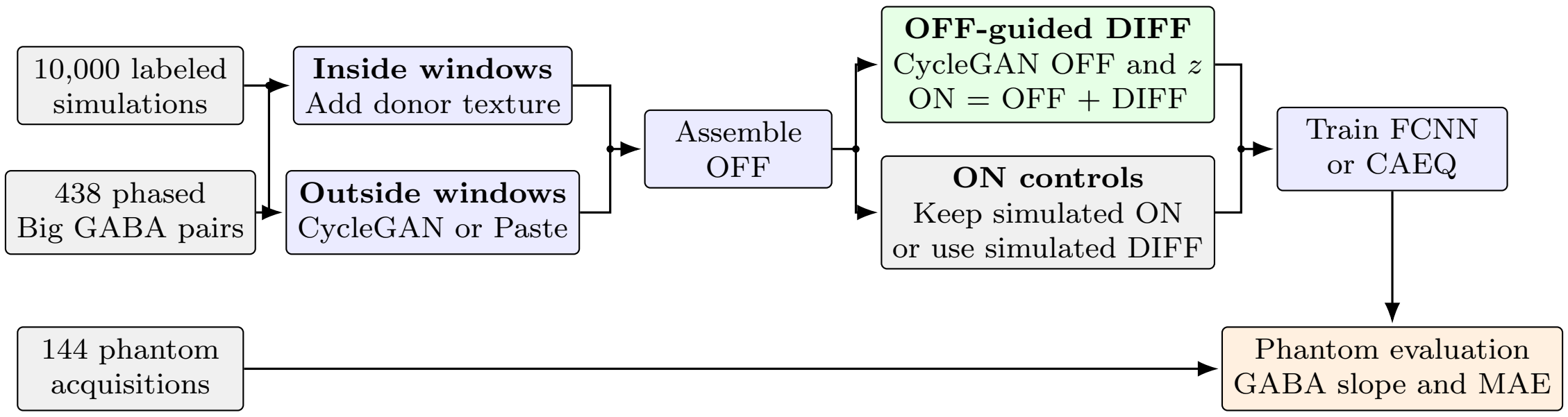
\begin{figure}[!t]
  \floatconts
  {fig:overview}
  {\caption{Training and evaluation with region-constrained and OFF-guided augmentation. Paste and CycleGAN share within-window texture. The OFF-guided branch uses CycleGAN OFF to generate DIFF and reconstruct ON. Known-concentration phantoms provide the benchmark for GABA slope and MAE.}}
  {\centering
    \begin{tikzpicture}[x=1cm,y=1cm,>=Latex,
        box/.style={draw,rounded corners=1.5pt,align=center,minimum height=.72cm,inner sep=3pt,font=\scriptsize},
      arr/.style={->,semithick,shorten >=.7pt}]
      \node[box,fill=gray!12,minimum width=2.15cm] (sim) at (1.16,3.04) {$10{,}000$ labeled\\simulations};
      \node[box,fill=gray!12,minimum width=2.15cm] (don) at (1.16,1.83) {$438$ phased\\Big GABA pairs};
      \node[box,fill=blue!8,minimum width=2.65cm] (inner) at (4.04,3.04) {\textbf{Inside windows}\\Add donor texture};
      \node[box,fill=blue!8,minimum width=2.65cm] (outer) at (4.04,1.83) {\textbf{Outside windows}\\CycleGAN or Paste};
      \node[box,fill=blue!8,minimum width=1.78cm] (off) at (6.95,2.435) {Assemble\\OFF};
      \node[box,fill=green!10,minimum width=2.54cm] (guided) at (9.90,3.24) {\textbf{OFF-guided DIFF}\\CycleGAN OFF and $z$\\ON = OFF + DIFF};
      \node[box,fill=gray!12,minimum width=2.54cm] (oncontrol) at (9.90,1.83) {\textbf{ON controls}\\Keep simulated ON\\or use simulated DIFF};
      \node[box,fill=blue!8,minimum width=2.19cm] (fit) at (13.18,2.435) {Train FCNN\\or CAEQ};
      \node[box,fill=gray!12,minimum width=2.15cm] (pha) at (1.16,.34) {$144$ phantom\\acquisitions};
      \node[box,fill=orange!12,minimum width=2.19cm] (eval) at (13.18,.34) {Phantom evaluation\\GABA slope and MAE};
      \coordinate (inputs) at (2.48,2.435);
      \coordinate (bands) at (5.73,2.435);
      \coordinate (branches) at (8.07,2.435);
      \coordinate (pairs) at (11.74,2.435);
      \draw[arr] (sim.east) -- (inner.west);
      \draw[arr] (don.east) -- (outer.west);
      \draw[semithick] (inputs |- sim.east) -- (inputs |- don.east);
      \fill (inputs |- sim.east) circle[radius=1pt] (inputs |- don.east) circle[radius=1pt];
      \draw[semithick] (inner.east) -| (bands) (outer.east) -| (bands);
      \draw[arr] (bands) -- (off.west);
      \fill (bands) circle[radius=1pt];
      \draw[semithick] (off.east) -- (branches);
      \draw[arr] (branches) |- (guided.west);
      \draw[arr] (branches) |- (oncontrol.west);
      \fill (branches) circle[radius=1pt];
      \draw[semithick] (guided.east) -| (pairs) (oncontrol.east) -| (pairs);
      \draw[arr] (pairs) -- (fit.west);
      \fill (pairs) circle[radius=1pt];
      \draw[arr] (fit.south) -- (eval.north);
      \draw[arr] (pha.east) -- (eval.west);
  \end{tikzpicture}}
\end{figure}

\subsection{Region-constrained augmentation}

The W10 reference windows are $3.95$--$3.65$, $3.35$--$2.85$, and \qtyrange{2.55}{1.80}{\ppm} (Figure~\ref{fig:constructions}). On the \qty{2}{\hertz} basis grid they retain \qty{99.6}{\percent} of GABA OFF and \qty{97.9}{\percent} of GABA DIFF energy. Each donor pair is divided by its W10 OFF peak magnitude.

Let $x_i$ be noisy simulated OFF in native units, $d_i$ normalized donor OFF, and $m$ the binary W10 mask. W10 peaks are $1$ for $d_i$ and vary across core simulations (median $0.72$, 5th--95th percentiles $0.25$--$0.99$), so relative texture strength varies by row. Donor texture is $t_i=d_i-\mathcal{L}(d_i)$, with $\mathcal{L}$ a $33$-bin moving average (about \qty{7}{\hertz}). Inside W10 both methods use $b_i=m\odot(x_i+0.5t_i)$, with elementwise product $\odot$. The high-pass texture can retain narrow lines. The resulting OFF spectra are
\begin{equation}\label{eq:off-construction}
  \begin{aligned}
    \hat{x}_{i,\mathrm{Paste}} &= b_i+(1-m)\odot(x_i+d_i-\bar{x}),\\
    \hat{x}_{i,\mathrm{CG}} &= b_i+(1-m)\odot G_{\mathrm{OFF}}(x_i).
  \end{aligned}
\end{equation}
Here $\bar{x}$ is the mean noisy training OFF. $G_{\mathrm{OFF}}$ divides the input by its simulated W10 OFF peak and restores that scale after CycleGAN generation~\citep{zhu2017}. The measured-domain discriminator sees only the outer band.

Texture-only retains simulated outer bands. Gaussian, Smooth, and Residual match the RMS amplitude of the Paste change, with Residual matching only the real component. Shuffled CycleGAN reassigns generated outer bands within each split before recipient scaling.

\begin{figure}[!t]
  \floatconts
  {fig:constructions}
  {\caption{Reference windows (regions of interest, ROI 1--3, shaded). (a) Simulated OFF and the phased Big GABA OFF closest to the pointwise median of $438$ magnitudes normalized by their full-band maxima. (b) Simulated OFF basis spectra on the resampled grid. Percentages use only OFF basis energy as the denominator. The label diagnostic uses total OFF+ON energy.}}
  {\includegraphics[width=\linewidth]{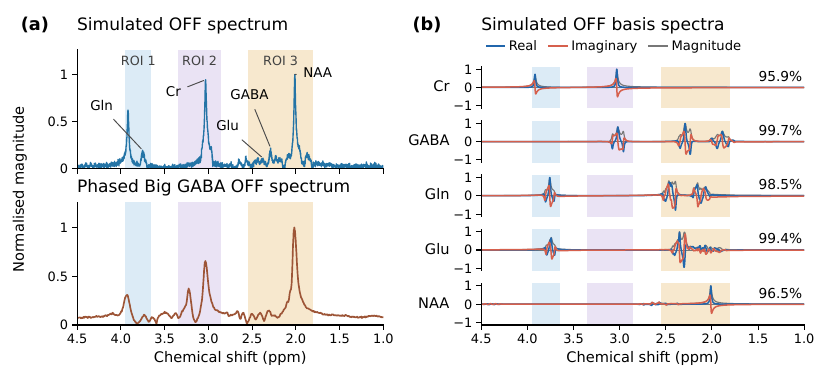}}
\end{figure}

\subsection{OFF-guided difference-spectrum generation}

Let $\hat{x}_i^{\mathrm{OFF}}$ be the Paste or CycleGAN output of Equation~\eqref{eq:off-construction}. OFF-only retains simulated ON. For DIFF-based reconstructions, we set
\begin{equation}\label{eq:on-reconstruction}
  \hat{x}_i^{\mathrm{ON}}=\hat{x}_i^{\mathrm{OFF}}+\tilde{x}_i^{\mathrm{DIFF}}.
\end{equation}
The simDIFF variants use noisy simulated ON minus OFF before scaling. For OFF-guided DIFF, let $c_i=\max_k|\hat{x}_{i,\mathrm{CG}}[k]|$ be the full-band peak magnitude of CycleGAN-augmented OFF. The conditional generator $G_{\mathrm{DIFF}}$ predicts DIFF in scaled units, giving the native-scale difference
\begin{equation}\label{eq:guided-diff}
  \tilde{x}_i^{\mathrm{DIFF}} = c_i\,G_{\mathrm{DIFF}}(\hat{x}_{i,\mathrm{CG}}/c_i,z_i),
  \qquad z_i\sim\mathcal{N}(\mathbf{0},I_{16}).
\end{equation}
The factor $c_i$ restores the DIFF scale before addition to the fixed OFF. The generator uses adversarial losses for reconstructed ON and generated DIFF. An $L_1$ pairing term matches reconstructed ON to the donor ON for measured pairs. For simulated pairs, two $L_1$ terms anchor the low-pass DIFF to simulated ON minus augmented OFF and the reconstructed ON inside W10 to simulated ON.

Bounded residual adds a bounded, OFF-dependent change to simulated DIFF outside W10, with OFF fixed. Joint generates both states outside W10 and transfers donor texture inside (augmentation variants and generator recipes in Tables~\ref{tab:arms} and~\ref{tab:generators}).

\subsection{Quantifiers and controlled training}
\label{sec:matched-scaling}

We compare direct regression with joint reconstruction and concentration prediction~\citep{ourbaseline2026}. CAEQ shares an encoder between a clean-spectrum decoder and a concentration branch, using tanh activations and a sigmoid concentration output. The adapted FCNN uses five one-dimensional convolutions with concatenated rectified linear units and max pooling, followed by two dense layers with rectified hidden and linear output activations~\citep{hatami2018}. Both receive real and imaginary OFF and ON.

For a constructed OFF/ON pair $X_i$, the quantifier input is
\begin{equation}\label{eq:input}
  U_i=q\odot(X_i/s_i),\qquad s_i=\rho_i a_i,
\end{equation}
Here $q$ is a binary input mask and $a_i$ the W10 complex OFF peak of the unaugmented noisy simulation or phantom. $\rho_i$ comes from full-band to W10 OFF peak ratios in Paste without within-window transfer. Within each block we permute factors across the $10{,}000$ core simulations and sample with replacement for the $100{,}000$-simulation follow-up and phantoms. Both edit states and all configurations share the row divisor. The companion protocol uses each pair's full-band complex OFF peak.

Core comparisons use the full band. The mask sweep scales W10 half-widths by $0.5$, $1$, $1.5$, and $2$ (W05--W20). CAEQ applies the same mask to its clean target, scaled by its own full-band OFF peak.

Simulated training labels are divided by their sum. Configurations share simulation and donor splits and assignments in three blocks, plus initialization and example order at each of five quantifier seeds per block. The selected \qty{2}{\hertz}, $100{,}000$-simulation follow-up reuses the generators.

\subsection{Evaluation and statistical analysis}

For each fit, we regress predicted on prepared max-normalized GABA with an intercept and inverse experiment-size weights. A slope of one indicates no linear compression or expansion across pooled acquisitions. We average MAE within each experiment and weight experiments equally. Both endpoints are averaged over seeds and then blocks. Pointwise \qty{95}{\percent} intervals use $10{,}000$ paired bootstrap draws over experiments and blocks, refitting the slope per model in each draw. Paired bootstrap slope tests and exact two-sided Wilcoxon tests on ten paired experiment MAEs use the Holm families in Appendix~\ref{sec:statistics}.

The constant predictor ignores the spectrum. LCModel fits OFF or DIFF using FID-A and Purdue bases~\citep{ourbaseline2026}. We chose LCModel references and selected the $100{,}000$-simulation configurations by GABA MAE and slope at $10{,}000$ simulations, using the evaluation phantoms. Reference MAE tests are unadjusted, and follow-up intervals and tests do not account for selection.

In vivo, we compare GABA/Cr ratios with LCModel on quality-checked, held-out \qty{68}{\milli\second} donors.

\section{Results}

Core comparisons use $10{,}000$ simulations, full-band inputs, and matched divisors. All phantom results weight experiments equally. Appendix~\ref{sec:complete-results} (Tables~\ref{tab:primary-gaba}--\ref{tab:published-gaba}) collects the detailed contrasts and adjusted tests.

\subsection{Region-constrained generation improves GABA quantification}

With simulated ON fixed, CycleGAN increased the FCNN slope from $0.452$ to $0.533$ and lowered MAE from $0.197$ to $0.155$ relative to Simulation, with lower MAE in all ten experiments (Table~\ref{tab:core}).

At fixed within-window texture, CycleGAN increased FCNN slope by $0.038$ (\qty{95}{\percent} CI \ci{0.016}{0.059}) and reduced MAE (change $-0.0332$, \qty{95}{\percent} CI \ci{-0.0536}{-0.0171}) relative to Paste. For CAEQ, slope increased by $0.083$ and the MAE difference remained uncertain.

\begin{table}[!t]
  \floatconts
  {tab:core}
  {\caption{GABA slope and MAE at $10{,}000$ simulations with full-band inputs and matched divisors. Changes from Simulation have pointwise \qty{95}{\percent} paired bootstrap intervals. Bold marks the slope closest to one and the lowest MAE among the listed configurations per model.}}
  {\setlength{\tabcolsep}{3.3pt}
    \begin{tabular}{@{}lcccc@{}}
      \toprule
      & \multicolumn{2}{c}{GABA slope} & \multicolumn{2}{c}{GABA MAE}\\
      \cmidrule(lr){2-3}\cmidrule(lr){4-5}
      Configuration & Value & Change [CI] & Value & Change [CI]\\
      \midrule
      FCNN Simulation & $0.452$ & -- & $0.197$ & --\\
      \enspace Paste & $0.495$ & $+0.043$ \ci{0.024}{0.066} & $0.188$ & $-0.0088$ \ci{-0.0154}{-0.0009}\\
      \enspace CycleGAN & $0.533$ & $+0.081$ \ci{0.049}{0.114} & $0.155$ & $-0.0420$ \ci{-0.0597}{-0.0272}\\
      \enspace CycleGAN-simDIFF & $0.534$ & $+0.083$ \ci{0.056}{0.108} & $0.153$ & $-0.0438$ \ci{-0.0632}{-0.0266}\\
      \enspace OFF-guided DIFF & $\mathbf{0.618}$ & $+0.166$ \ci{0.116}{0.215} & $\mathbf{0.132}$ & $-0.0650$ \ci{-0.0958}{-0.0376}\\
      \midrule
      CAEQ Simulation & $0.578$ & -- & $0.139$ & --\\
      \enspace Paste & $0.516$ & $-0.061$ \ci{-0.112}{-0.018} & $0.158$ & $+0.0189$ \ci{0.0014}{0.0386}\\
      \enspace CycleGAN & $0.599$ & $+0.021$ \ci{-0.025}{0.061} & $0.127$ & $-0.0125$ \ci{-0.0233}{-0.0029}\\
      \enspace CycleGAN-simDIFF & $\mathbf{0.613}$ & $+0.035$ \ci{-0.006}{0.078} & $\mathbf{0.115}$ & $-0.0240$ \ci{-0.0370}{-0.0124}\\
      \enspace Paste-simDIFF & $0.455$ & $-0.123$ \ci{-0.180}{-0.081} & $0.188$ & $+0.0486$ \ci{0.0256}{0.0757}\\
      \bottomrule
  \end{tabular}}
\end{table}

CycleGAN lowered GABA MAE relative to all four controls for FCNN and relative to Texture-only and Smooth for CAEQ. The controls showed no clear MAE gain over Simulation.

Shuffling the generated outer bands lowered slope and raised MAE in both quantifiers relative to unshuffled CycleGAN.

\subsection{OFF-guided DIFF generation improves FCNN concentration response}

At $10{,}000$ simulations, FCNN with OFF-guided DIFF improved both endpoints relative to Simulation.

At fixed CycleGAN-augmented OFF, generating DIFF increased FCNN slope from $0.533$ to $0.618$ (change $+0.085$, \qty{95}{\percent} CI \ci{0.045}{0.123}) relative to OFF-only CycleGAN, with uncertain additional MAE benefit. Retaining simulated DIFF gave estimates close to OFF-only CycleGAN.

CAEQ with CycleGAN-simDIFF lowered MAE in all ten experiments relative to Simulation, with an uncertain slope gain and an inconclusive direct comparison with OFF-only CycleGAN. Paste-simDIFF worsened both estimates relative to Simulation. CAEQ with OFF-guided DIFF showed no clear gain over matched Simulation, with slope change $+0.054$ (\qty{95}{\percent} CI \ci{-0.050}{0.124}) and MAE change $-0.017$ (\ci{-0.048}{0.018})~\citep{resultsmrsgen}.

\subsection{Quantification gains with \texorpdfstring{$100{,}000$}{100,000} simulations}

At $100{,}000$ simulations, FCNN with OFF-guided DIFF increased slope from $0.473$ to $0.713$ (change $+0.239$, \qty{95}{\percent} CI \ci{0.163}{0.308}) relative to matched Simulation. MAE fell by about \qty{42}{\percent}, from $0.206$ to $0.119$ (change $-0.0871$, \qty{95}{\percent} CI \ci{-0.1183}{-0.0555}), with reductions in all ten experiments (Table~\ref{tab:followup} and Figure~\ref{fig:experiment-deltas}).

Compared with $10{,}000$ simulations, FCNN OFF-guided DIFF increased slope by $0.095$, with uncertain additional MAE benefit.

For CAEQ under matched divisors, CycleGAN-simDIFF lowered the MAE point estimate from $0.133$ to $0.110$, with an inconclusive adjusted MAE test. OFF-guided DIFF showed no clear gain over Simulation.

Selection and follow-up used the same ten experiments, with no adjustment for selection. Choosing by $10{,}000$-row GABA MAE on five experiments selected FCNN OFF-guided DIFF in $236$ of $252$ splits. On the other five experiments, the FCNN choices lowered MAE versus Simulation in every split (median change $-0.063$) and in all $236$ splits with a corresponding $100{,}000$-row fit (median $-0.086$). CAEQ chose CycleGAN-simDIFF in $104$ splits, and the selected CAEQ configurations lowered held-out MAE in \qty{85}{\percent} of splits at $10{,}000$ rows (median $-0.018$). This retrospective check covers MAE only (Appendix~\ref{sec:followup}).

\begin{figure}[!t]
  \floatconts
  {fig:experiment-deltas}
  {\caption{GABA contrasts for the selected $100{,}000$-row, \qty{2}{\hertz} configurations against their matched Simulation baselines. (a) MAE differences by phantom experiment, averaged over the three blocks. (b) Differences in the experiment-weighted slope fitted across acquisitions, with pointwise \qty{95}{\percent} paired bootstrap intervals.}}
  {\centering
    \begin{tikzpicture}
      \begin{axis}[width=.97\linewidth,height=4.2cm,
          xlabel={Phantom experiment},ylabel={GABA MAE difference},
          title={(a)},title style={font=\scriptsize,at={(0,1.02)},anchor=south west},
          xmin=-.55,xmax=9.55,ymin=-.177,ymax=.09,
          xtick={0,...,9},xticklabels={E1,E2,E3,E4,E6,E7,E8,E9,E11,E14},
          ytick={-.15,-.10,-.05,0,.05},
          tick label style={font=\scriptsize},label style={font=\scriptsize},
          yticklabel style={/pgf/number format/fixed,/pgf/number format/precision=2},
          legend style={font=\scriptsize,at={(.5,1.02)},anchor=south,draw=none,column sep=4pt},
        legend columns=3]
        \addplot[black!55,dashed,forget plot] coordinates {(-.55,0) (9.55,0)};
        \addplot[only marks,mark=*,blue!65!black,mark size=1.9pt]
        table[col sep=comma,x expr=\coordindex-.19,y=fcnn_h] {figures/figure3_100k_experiment_deltas.csv};
        \addplot[only marks,mark=square*,orange!70!black,mark size=1.9pt]
        table[col sep=comma,x expr=\coordindex,y=caeq_simdiff] {figures/figure3_100k_experiment_deltas.csv};
        \addplot[only marks,mark=triangle*,teal!85!black,mark size=2.3pt]
        table[col sep=comma,x expr=\coordindex+.19,y=caeq_h] {figures/figure3_100k_experiment_deltas.csv};
        \legend{FCNN OFF-guided DIFF,CAEQ CycleGAN-simDIFF,CAEQ OFF-guided DIFF}
      \end{axis}
    \end{tikzpicture}\par
    \begin{tikzpicture}
      \begin{axis}[scale only axis,width=.70\linewidth,height=1.8cm,
          xlabel={GABA slope difference},xmin=-0.14,xmax=0.33,
          ymin=-0.65,ymax=2.65,xtick={-0.1,0,0.1,0.2,0.3},ytick={2,1,0},
          yticklabels={FCNN OFF-guided DIFF,CAEQ CycleGAN-simDIFF,CAEQ OFF-guided DIFF},
          ytick style={draw=none},tick label style={font=\scriptsize},
          label style={font=\scriptsize},
        title={(b)},title style={font=\scriptsize,at={(0,1.02)},anchor=south west}]
        \addplot[black!55,dashed] coordinates {(0,-0.65) (0,2.65)};
        \addplot[blue!65!black,semithick] coordinates {(0.163,2) (0.308,2)};
        \addplot[only marks,mark=*,blue!65!black,mark size=1.9pt] coordinates {(0.239,2)};
        \addplot[orange!70!black,semithick] coordinates {(-0.086,1) (0.069,1)};
        \addplot[only marks,mark=square*,orange!70!black,mark size=1.9pt] coordinates {(-0.009,1)};
        \addplot[teal!85!black,semithick] coordinates {(-0.118,0) (0.102,0)};
        \addplot[only marks,mark=triangle*,teal!85!black,mark size=2.3pt] coordinates {(0.004,0)};
      \end{axis}
  \end{tikzpicture}\par}
\end{figure}
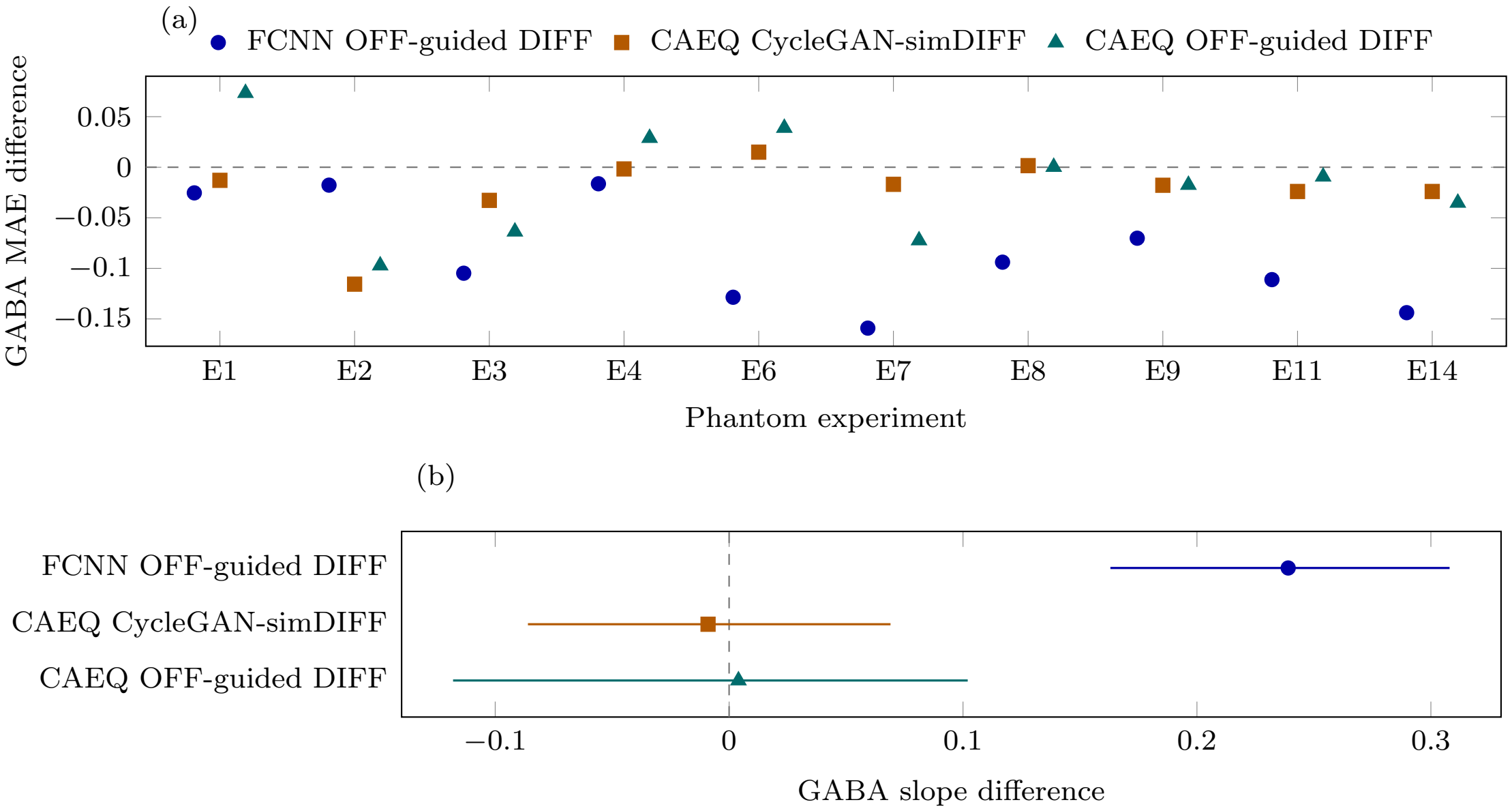

\subsection{Augmentation gains extend to an alternative quantification protocol}
\label{sec:companion}

To test whether gains carry over to a different training setup, we reran the comparison using the companion benchmark protocol~\citep{ourbaseline2026}. It uses real OFF/ON for FCNN and complex OFF/ON/DIFF for CAEQ, with all channels scaled by the pair's full-band complex OFF maximum. Training uses all $100{,}000$ simulations without a validation split, with two seeds per block and early stopping on training loss.

Under the companion protocol on the same phantoms, OFF-guided DIFF improved slope and lowered GABA MAE by about \qty{30}{\percent} for both quantifiers relative to their protocol-specific Simulation baselines.

FCNN OFF-guided DIFF and CAEQ CycleGAN-simDIFF each lowered MAE relative to the selected LCModel FID-A DIFF fit in eight of ten experiments. Unaugmented CAEQ also had a lower mean MAE point estimate.

In cross-protocol comparisons, both configurations had lower MAE than the corresponding published simulation-only checkpoints. Comparisons with QNet-basis were inconclusive.

\begin{table}[!t]
  \floatconts
  {tab:followup}
  {\caption{GABA slope and MAE at $100{,}000$ simulations and \qty{2}{\hertz}. Changes from Simulation have pointwise \qty{95}{\percent} paired bootstrap intervals. Bold marks the slope closest to one and the lowest MAE per setup and model. Intervals and tests do not adjust for selection on the same benchmark.}}
  {\setlength{\tabcolsep}{3.5pt}
    \begin{tabular}{@{}lcccc@{}}
      \toprule
      & \multicolumn{2}{c}{GABA slope} & \multicolumn{2}{c}{GABA MAE}\\
      \cmidrule(lr){2-3}\cmidrule(lr){4-5}
      Configuration & Value & Change [CI] & Value & Change [CI]\\
      \midrule
      \multicolumn{5}{@{}l}{Matched divisor}\\
      FCNN Simulation & $0.473$ & -- & $0.206$ & --\\
      \enspace OFF-guided DIFF & $\mathbf{0.713}$ & $+0.239$ \ci{0.163}{0.308} & $\mathbf{0.119}$ & $-0.0871$ \ci{-0.1183}{-0.0555}\\
      CAEQ Simulation & $0.606$ & -- & $0.133$ & --\\
      \enspace CycleGAN-simDIFF & $0.598$ & $-0.009$ \ci{-0.086}{0.069} & $\mathbf{0.110}$ & $-0.0229$ \ci{-0.0481}{-0.0053}\\
      \enspace OFF-guided DIFF & $\mathbf{0.610}$ & $+0.004$ \ci{-0.118}{0.102} & $0.117$ & $-0.0154$ \ci{-0.0499}{0.0185}\\
      \midrule
      \multicolumn{5}{@{}l}{Companion protocol (own OFF maximum)}\\
      FCNN Simulation & $0.485$ & -- & $0.179$ & --\\
      \enspace OFF-guided DIFF & $\mathbf{0.698}$ & $+0.212$ \ci{0.118}{0.284} & $\mathbf{0.126}$ & $-0.0531$ \ci{-0.0744}{-0.0313}\\
      CAEQ Simulation & $0.509$ & -- & $0.176$ & --\\
      \enspace OFF-guided DIFF & $\mathbf{0.682}$ & $+0.173$ \ci{0.106}{0.242} & $\mathbf{0.122}$ & $-0.0542$ \ci{-0.0862}{-0.0221}\\
      \bottomrule
  \end{tabular}}
\end{table}

\subsection{Effects of spectral coverage and simulation settings}

W05 raised GABA MAE in every tested configuration, and W10 showed no clear GABA MAE reduction relative to the full band for CAEQ Simulation (Figure~\ref{fig:width}). Both CAEQ inputs and targets were masked.

For CAEQ Simulation, W10 lowered Cr MAE by $0.0881$ relative to the full band (window-width results in Appendix~\ref{sec:constructions}, \emph{Basis coverage and window widths}).

For CAEQ, W05 lowered slope relative to W10, and W15 and W20 lowered Paste MAE relative to W10. For Simulation alone, broader linewidths at $10{,}000$ rows and more \qty{2}{\hertz} rows showed no clear GABA gain. At $100{,}000$ rows, the broader-linewidth setup increased FCNN OFF-guided DIFF slope from $0.713$ to $0.835$, with no MAE reduction.

\section{Discussion}

Under matched divisors, simulation-only FCNN had higher GABA MAE than CAEQ at $10{,}000$ rows ($0.197$ versus $0.139$). At both training sizes, FCNN OFF-guided DIFF reached lower MAE point estimates than the corresponding CAEQ Simulation baselines ($0.132$ versus $0.139$ and $0.119$ versus $0.133$). CAEQ CycleGAN-simDIFF had the lowest MAE in Table~\ref{tab:core} ($0.115$).

At fixed window texture, CycleGAN improved both FCNN endpoints over Paste. It lowered GABA MAE versus all four non-learned controls for FCNN and versus Texture-only and Smooth for CAEQ\@. Shuffling worsened both endpoints in both quantifiers, consistent with a benefit of row-matched generation, but broke alignment with labels, inner OFF, and ON together. The non-learned controls matched Paste amplitude, leaving the role of CycleGAN amplitude unresolved.

At fixed augmented OFF, OFF-guided DIFF further improved FCNN slope, with an uncertain additional MAE benefit. Unlike retaining simulated DIFF, conditioning its generation on augmented OFF allows the difference spectrum to adapt to the modified spectral context. This may help the quantifier learn concentration-related information from the paired edit states.

For CAEQ, CycleGAN-simDIFF lowered MAE at $10{,}000$ simulations with uncertain slope gain. OFF-guided DIFF improved both endpoints under the companion protocol but showed no clear gain with matched divisors~\citep{resultsmrsgen}. The rerun changes channels, scaling, and training together, so their effects cannot be separated. Augmentation should be assessed with the intended quantifier and protocol as well as by spectral properties.

Basis projection detected changes resembling NAA and Glu after window texture transfer. With projected-label correction, OFF-only CycleGAN still lowered GABA MAE for both quantifiers. FCNN slope fell from $0.533$ to $0.475$, leaving an uncertain gain over Simulation.

Split-selected FCNN configurations lowered held-out MAE in every retrospective split. A second OFF-only CycleGAN seed gave similar results. In vivo, FCNN OFF-guided DIFF gave vendor GABA/Cr medians within \qty{6}{\percent} of LCModel; other models gave about $1.7$--$2.4$ times the LCModel medians. Within-vendor correlations for FCNN OFF-guided DIFF were weak, and LCModel is not ground truth. Windows, configurations, and LCModel fits were chosen on the same single-site benchmark of relative GABA. We did not test label correction for OFF-guided DIFF. In vivo splits held out donor groups within blocks, not sites (Appendices~\ref{sec:label-preservation} and~\ref{sec:followup}).

\section{Conclusion}

On MEGA-PRESS phantoms, region-constrained augmentation and OFF-guided DIFF improved FCNN slope and MAE for relative GABA with the original labels. Under the companion protocol, OFF-guided DIFF lowered MAE by about \qty{30}{\percent} for both quantifiers. Reporting both endpoints and checking label preservation help interpret these gains. Future work should strengthen label preservation and test fixed configurations on independent multisite phantoms and against independent in vivo references.

\paragraph{Ethics statement.} Big GABA acquisition and anonymized data sharing followed each site's institutional review board requirements~\citep{mikkelsen2017,mikkelsen2019}.

\paragraph{Acknowledgements.} We thank the Big GABA consortium for sharing data with NIH support (R01 EB016089), the Osprey developers for the processing documentation, and Stephen Provencher for LCModel. Cardiff University's School of Computational and Mathematical Sciences funds Jiayu Xu's PhD. The Cardiff University--National Institute of Informatics exchange program and NVIDIA Academic Grant Program supported this work. We used RTX PRO 6000 GPUs.

\paragraph{Use of artificial intelligence (AI).} AI tools were used to assist with language editing, formatting, and presentation refinement.

\paragraph{Code and results availability.} Code: MRSNet~\citep{mrsnet23} and the LCModel baseline~\citep{mrsmegapresslcmodel}. Results: Results--MRS-GEN v1.0~\citep{resultsmrsgen} (Appendix~\ref{sec:reproducibility}).

\clearpage
\bibliography{references}

@article{lee2019,
  author  = {Lee, H. H. and Kim, H.},
  title   = {Intact metabolite spectrum mining by deep learning in proton magnetic resonance spectroscopy of the brain},
  journal = {Magn Reson Med},
  year    = {2019},
  volume  = {82},
  number  = {1},
  pages   = {33--48},
  doi     = {10.1002/mrm.27727}
}

@inproceedings{hatami2018,
  author    = {Hatami, N. and Sdika, M. and Ratiney, H.},
  title     = {Magnetic resonance spectroscopy quantification using deep learning},
  booktitle = {Medical Image Computing and Computer Assisted Intervention -- MICCAI 2018},
  series    = {Lecture Notes in Computer Science},
  publisher = {Springer},
  volume    = {11070},
  pages     = {467--475},
  year      = {2018},
  doi       = {10.1007/978-3-030-00928-1_53}
}

@article{rizzo2023,
  author  = {Rizzo, R. and Dziadosz, M. and Kyathanahally, S. P. and Shamaei, A. and Kreis, R.},
  title   = {Quantification of {MR} spectra by deep learning in an idealized setting: Investigation of forms of input, network architectures, optimization by ensembles of networks, and training bias},
  journal = {Magn Reson Med},
  year    = {2023},
  volume  = {89},
  pages   = {1707--1727},
  doi     = {10.1002/mrm.29561}
}

@inproceedings{zhu2017,
  author    = {Zhu, J. Y. and Park, T. and Isola, P. and Efros, A. A.},
  title     = {Unpaired image-to-image translation using cycle-consistent adversarial networks},
  booktitle = {Proceedings of the IEEE International Conference on Computer Vision},
  year      = {2017},
  pages     = {2242--2251},
  doi       = {10.1109/ICCV.2017.244}
}

@inproceedings{hoffman2018,
  author    = {Hoffman, J. and Tzeng, E. and Park, T. and others},
  title     = {{CyCADA}: Cycle-consistent adversarial domain adaptation},
  booktitle = {ICML},
  year      = {2018}
}

@inproceedings{shrivastava2017,
  author    = {Shrivastava, A. and Pfister, T. and Tuzel, O. and Susskind, J. and Wang, W. and Webb, R.},
  title     = {Learning from simulated and unsupervised images through adversarial training},
  booktitle = {CVPR},
  year      = {2017}
}

@article{simpson2017,
  author  = {Simpson, R. and Devenyi, G. A. and Jezzard, P. and Hennessy, T. J. and Near, J.},
  title   = {Advanced processing and simulation of {MRS} data using the {FID} appliance ({FID-A})---An open source, {MATLAB}-based toolkit},
  journal = {Magn Reson Med},
  year    = {2017},
  volume  = {77},
  number  = {1},
  pages   = {23--33},
  doi     = {10.1002/mrm.26091}
}

@article{mikkelsen2017,
  author  = {Mikkelsen, M. and Barker, P. B. and Bhattacharyya, P. K. and others},
  title   = {Big {GABA}: Edited {MR} spectroscopy at 24 research sites},
  journal = {NeuroImage},
  year    = {2017},
  volume  = {159},
  pages   = {32--45},
  doi     = {10.1016/j.neuroimage.2017.07.021}
}

@article{chen2026,
  author  = {Chen, Dicheng and Cai, Ziwei and Huang, Zheyi and Zhang, Jialue and Qian, Chen and Jiang, Xianwang and Xu, Qin and Chen, Huajun and Guo, Di and Qu, Xiaobo},
  title   = {Magnetic Resonance Spectroscopy Deep Learning with Magnetic Resonance Background Generator Enables In Vivo Metabolite Quantification of Hepatic Encephalopathy},
  journal = {IEEE Trans Biomed Eng},
  year    = {2026},
  note    = {Advance online publication},
  doi     = {10.1109/TBME.2026.3707534}
}

@article{maruyama2025,
  author  = {Maruyama, Shuki and Takeshima, Hidenori},
  title   = {Generating Synthetic {MR} Spectroscopic Imaging Data with Generative Adversarial Networks to Train Machine Learning Models},
  journal = {Magnetic Resonance in Medical Sciences},
  year    = {2025},
  volume  = {24},
  number  = {4},
  eid     = {mp.2023-0125},
  doi     = {10.2463/mrms.mp.2023-0125}
}

@misc{vandesande2026,
  author = {van de Sande, Dennis M. J. and Merkofer, Julian P. and Amirrajab, Sina and Veta, Mitko and Drenthen, Gerhard S. and Jansen, Jacobus F. A. and Breeuwer, Marcel},
  title  = {Data-driven Synthesis of Magnetic Resonance Spectroscopy Data using a Variational Autoencoder},
  year   = {2026},
  note   = {arXiv preprint \href{https://arxiv.org/abs/2603.00736}{arXiv:2603.00736}}
}

@article{wu2026,
  author  = {Wu, Christopher J. and Kegeles, Lawrence S. and Rothman, Douglas L. and Guo, Jia},
  title   = {{Q-MRS}: Quantitative Magnetic Resonance Spectral Analysis Using Deep Learning},
  journal = {NMR Biomed},
  year    = {2026},
  volume  = {39},
  number  = {5},
  pages   = {e70279},
  doi     = {10.1002/nbm.70279}
}

@article{lamaster2025,
  author  = {LaMaster, John and Oeltzschner, Georg and Li, Yan},
  title   = {{MRS-Sim}: Open-Source Framework for Simulating In Vivo-Like Magnetic Resonance Spectra},
  journal = {NMR Biomed},
  year    = {2025},
  volume  = {38},
  number  = {10},
  pages   = {e70130},
  doi     = {10.1002/nbm.70130}
}

@article{mescher1998,
  author  = {Mescher, M. and Merkle, H. and Kirsch, J. and Garwood, M. and Gruetter, R.},
  title   = {Simultaneous in vivo spectral editing and water suppression},
  journal = {NMR Biomed},
  year    = {1998},
  volume  = {11},
  number  = {6},
  pages   = {266--272},
  doi     = {10.1002/(SICI)1099-1492(199810)11:6<266::AID-NBM530>3.0.CO;2-J}
}

@article{mikkelsen2019,
  author  = {Mikkelsen, M. and Rimbault, D. L. and Barker, P. B. and others},
  title   = {Big {GABA II}: Water-referenced edited {MR} spectroscopy at 25 research sites},
  journal = {NeuroImage},
  year    = {2019},
  volume  = {191},
  pages   = {537--548},
  doi     = {10.1016/j.neuroimage.2019.02.059}
}

@misc{chandler2019,
  author = {Chandler, M. and Jenkins, C. and Shermer, S. M. and Langbein, F. C.},
  title  = {{MRSNet}: Metabolite Quantification from Edited Magnetic Resonance Spectra With Convolutional Neural Networks},
  year   = {2019},
  note   = {arXiv preprint \href{https://arxiv.org/abs/1909.03836}{arXiv:1909.03836}}
}

@misc{ourbaseline2026,
  author = {Ma, Z. and Shermer, S. M. and Karaku{\c{s}}, O. and Langbein, F. C.},
  title  = {The Sim-to-Real Gap in {MRS} Quantification: Phantom Validation of Simulation-Trained Networks for {GABA}},
  year   = {2026},
  note   = {arXiv preprint \href{https://arxiv.org/abs/2602.20289}{arXiv:2602.20289}}
}

@misc{jenkins2021,
  author = {Jenkins, C. and Chandler, M. and Langbein, F. C. and Shermer, S. M.},
  title  = {Benchmarking {GABA} Quantification: A Ground Truth Data Set and Comparative Analysis of {TARQUIN}, {LCModel}, {jMRUI} and {Gannet}},
  year   = {2021},
  note   = {arXiv preprint \href{https://arxiv.org/abs/1909.02163}{arXiv:1909.02163}}
}

@article{oeltzschner2020,
  author  = {Oeltzschner, Georg and Z{\"o}llner, Helge J. and Hui, S. C. N.
             and Mikkelsen, Mark and Saleh, M. G. and Tapper, Stefan and
             Edden, R. A. E.},
  title   = {{Osprey}: Open-source processing, reconstruction \& estimation
             of magnetic resonance spectroscopy data},
  journal = {Journal of Neuroscience Methods},
  year    = {2020},
  volume  = {343},
  pages   = {108827},
  doi     = {10.1016/j.jneumeth.2020.108827}
}

@misc{mrsnet23,
  author = {Xu, Jiayu and Ma, Zien and Chandler, Max and Karaku{\c{s}}, Oktay and Shermer, Sophie M. and Langbein, Frank C.},
  title  = {Code -- {MRSNet}},
  year   = {2026},
  doi    = {10.5281/zenodo.24935951},
  note   = {Software, version 2.3. \url{https://doi.org/10.5281/zenodo.24935951}}
}

@misc{resultsmrsgen,
  author = {Xu, Jiayu and Langbein, Frank C.},
  title  = {Results -- {MRS-GEN}},
  year   = {2026},
  note   = {Dataset, version 1.0 (tag v1.0, commit 2364d81). \url{https://qyber.black/mrs/results-mrs-gen}}
}

@misc{mrsmegapresslcmodel,
  author = {Langbein, Frank C. and Shermer, Sophie},
  title  = {{MRS MEGAPRESS/PRESS LCModel} Quantification Baseline},
  year   = {2026},
  doi    = {10.5281/zenodo.24938272},
  note   = {Software, version 1.0.1. \url{https://doi.org/10.5281/zenodo.24938272}}
}

\clearpage
\appendix

\section{Construction and endpoint details}
\label{sec:constructions}

\subsection{Augmentation configurations and generators}

\begin{table}[!htb]
  \floatconts
  {tab:arms}
  {\caption{Configuration key. Inner and outer refer to the fixed W10 augmentation windows. Input-mask variants reuse these constructions. The companion setup uses the same augmentations with its own inputs and training protocol.}}
  {
    \begin{tabular}{@{}l>{\raggedright\arraybackslash}p{0.17\linewidth}>{\raggedright\arraybackslash}p{0.25\linewidth}>{\raggedright\arraybackslash}p{0.27\linewidth}@{}}
      \toprule
      Configuration & Inner OFF & Outer OFF & ON construction\\
      \midrule
      Simulation & Simulated & Simulated & Simulated\\
      Texture-only & Donor transfer & Simulated & Simulated\\
      Paste & Donor transfer & Add donor minus mean simulated OFF & Simulated\\
      CycleGAN & Donor transfer & Generated replacement & Simulated\\
      Gaussian / Smooth & Donor transfer & Add Gaussian noise / cubic baseline & Simulated\\
      Residual & Donor transfer & Add LCModel fit residual to real component & Simulated\\
      Shuffled CycleGAN & Donor transfer & Another row's generated band & Simulated\\
      Paste-simDIFF & As Paste & As Paste & Augmented OFF + simulated DIFF\\
      CycleGAN-simDIFF & As CycleGAN & As CycleGAN & Augmented OFF + simulated DIFF\\
      Joint & Donor transfer & Joint generated OFF & Donor transfer inside; joint generated ON outside\\
      OFF-guided DIFF & As CycleGAN & As CycleGAN & Augmented OFF + generated DIFF\\
      Bounded residual & As CycleGAN & As CycleGAN & Augmented OFF + simulated DIFF + bounded residual\\
      \bottomrule
  \end{tabular}}
\end{table}

Donor transfer adds half the high-pass donor channel to the simulated channel. Residual adds the measured OFF minus its LCModel metabolite fit, retaining the fitted baseline, using \qty{68}{\milli\second} donors. Its RMS target is the real part of the Paste increment; Gaussian and Smooth match the complex increment's RMS. The shuffled configuration keeps the receiving row's inner OFF and simulated ON and uses the source row's generated outer OFF in native units. The two reduced-dose bounded residual configurations multiply its increment by $0.1$ or $0.2$. The projected-label, added-penalty and second-seed variants use the CycleGAN construction with the changes described in Appendix~\ref{sec:label-preservation}.

All generators use a one-dimensional residual encoder--decoder with widths $64$, $128$ and $256$, two stride-two reductions, six residual blocks, nearest-neighbor upsampling and a tanh output. The least-squares adversarial losses use convolutional patch discriminators with base width $64$, spectral normalization and no instance normalization. Adam uses $\beta_1=0.5$, $\beta_2=0.999$, and learning rate $2\times10^{-4}$ before any scheduling. Per block, we train for $50$ epochs with batch size $8$ and use the final checkpoint.

\begin{table}[!htb]
  \floatconts
  {tab:generators}
  {\caption{Generator recipes. The $L_1$ term weights are listed in the order of the terms. The two CycleGAN recipes use two generator updates per discriminator update, with two warmup epochs and cosine decay to one tenth of the base rate. The conditional recipes use a fixed rate.}}
  {
    \begin{tabular}{@{}>{\raggedright\arraybackslash}p{0.19\linewidth}>{\raggedright\arraybackslash}p{0.34\linewidth}>{\raggedright\arraybackslash}p{0.40\linewidth}@{}}
      \toprule
      Generator & Input and training domains & Generator losses\\
      \midrule
      OFF CycleGAN & Complex noisy simulated OFF and measured OFF; each example's W10 OFF maximum sets the scale. No random-vector input. & Least-squares adversarial (weight $1$ in each direction); simulated and measured $L_1$ cycle terms ($10$, $1$), measured reverse path detached for its cycle; $L_1$ identity ($0.5$).\\
      Joint & As OFF CycleGAN with four channels: real and imaginary OFF and ON, using the same scalar for both. & As OFF CycleGAN. Both generated channels are used outside W10.\\
      OFF-guided DIFF & Augmented simulated pairs and paired measured donors, scaled by the full-band OFF maximum. OFF and a $16$-component Gaussian random vector condition the generator by feature-wise affine modulation. & Adversarial ON and DIFF ($1$, $5$); measured ON pairing, low-pass DIFF matching to simulated ON minus CycleGAN-augmented OFF, and simulated ON preservation inside W10 ($10$, $10$, $20$).\\
      Bounded residual & As OFF-guided DIFF, with simulated DIFF from the matched Simulation row in the same units. The residual is zero inside W10 and bounded to $\pm 0.05$ per real/imaginary component in these units. & Adversarial ON and DIFF ($1$, $5$); measured ON identity, simulated DIFF preservation, and low-pass residual penalty ($10$, $10$, $20$).\\
      \bottomrule
  \end{tabular}}
\end{table}

The conditional generators use the same $33$-bin low-pass operation in their losses. Their spectral increments are converted back to the row's native scale before applying the matched divisor. For the $100{,}000$-row \qty{2}{\hertz} follow-up, generators are reused without retraining. The broader-line follow-up retrains the relevant generators on a matching linewidth distribution.

\subsection{Basis coverage and window widths}

On the \qty{2}{\hertz} basis grid, the W05 mask retains only \qty{72}{\percent} of GABA OFF energy and \qty{59}{\percent} of DIFF energy, consistent with its larger phantom GABA error. At \qty{8}{\hertz}, the W10 reference windows still retain \qty{98.9}{\percent} of GABA OFF energy and \qty{93.6}{\percent} of DIFF energy. The archived \path{window_coverage} directory for the core run gives the \qty{2}{\hertz} results in \path{basis_coverage.csv} and the \qty{8}{\hertz} results in \path{signal_ranges.csv}~\citep{resultsmrsgen}.

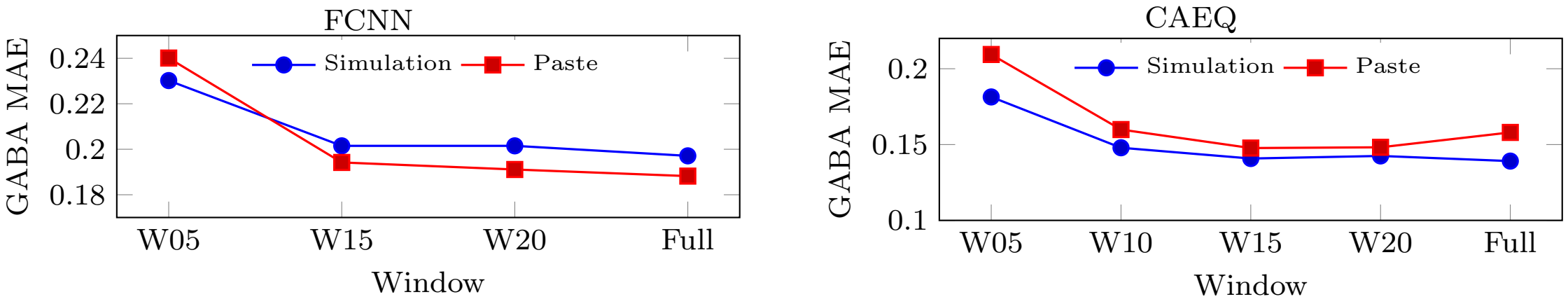
\begin{figure}[!htb]
  \floatconts
  {fig:width}
  {\caption{Experiment-weighted GABA MAE across input window widths. The core results use the full band for both quantifiers. W10 is the comparator only for CAEQ's width contrasts; FCNN's width contrasts use the full band. W05 loses GABA basis energy and raises error in every tested configuration.}}
  {
    \begin{minipage}{.49\linewidth}
      \centering\scriptsize FCNN\\[-2pt]
      \begin{tikzpicture}
        \begin{axis}[width=\linewidth,height=3.3cm,xlabel={Window},ylabel={GABA MAE},
            symbolic x coords={W05,W15,W20,Full},xtick=data,ymin=.17,ymax=.25,
          legend style={font=\tiny,at={(.5,.98)},anchor=north,draw=none},legend columns=2]
          \addplot+[mark=*,semithick] coordinates {(W05,.2302) (W15,.2015) (W20,.2015) (Full,.1971)};
          \addplot+[mark=square*,semithick] coordinates {(W05,.2401) (W15,.1942) (W20,.1911) (Full,.1882)};
          \legend{Simulation,Paste}
        \end{axis}
      \end{tikzpicture}
    \end{minipage}\hfill
    \begin{minipage}{.49\linewidth}
      \centering\scriptsize CAEQ\\[-2pt]
      \begin{tikzpicture}
        \begin{axis}[width=\linewidth,height=3.3cm,xlabel={Window},ylabel={GABA MAE},
            symbolic x coords={W05,W10,W15,W20,Full},xtick=data,ymin=.10,ymax=.22,
          legend style={font=\tiny,at={(.5,.98)},anchor=north,draw=none},legend columns=2]
          \addplot+[mark=*,semithick] coordinates {(W05,.1814) (W10,.1479) (W15,.1408) (W20,.1425) (Full,.1391)};
          \addplot+[mark=square*,semithick] coordinates {(W05,.2094) (W10,.1599) (W15,.1477) (W20,.1482) (Full,.1580)};
          \legend{Simulation,Paste}
        \end{axis}
      \end{tikzpicture}
  \end{minipage}}
\end{figure}

In CAEQ Simulation, W10 lowered Cr MAE relative to the full band by $0.0881$ (Holm Wilcoxon $p=0.012$). The input width that minimizes error thus depends on the metabolite.

\subsection{Matched divisor audit}

In Paste without within-window donor transfer, the full-band OFF maximum lay outside W10 for \qtyrange{5.45}{5.97}{\percent} of simulation rows across the three blocks. The ratio of full-band to W10 maxima reached $6.20$. The maximum OFF magnitude also lay outside W10 in ten of the $144$ phantom acquisitions, primarily because of failed water suppression. Matching the divisor prevents those outside-window changes from rescaling the retained signal across constructions.

\section{Additional comparisons}
\label{sec:complete-results}

\begin{table}[!htb]
  \floatconts
  {tab:primary-gaba}
  {\caption{Holm-adjusted $p$-values for the contrasts with Simulation in Tables~\ref{tab:core} and~\ref{tab:followup}: paired bootstrap tests for slope and Wilcoxon tests for MAE\@. Tests at $100{,}000$ simulations do not account for configuration selection.}}
  {
    \begin{tabular}{@{}lcc@{}}
      \toprule
      Model and construction & Slope $p$ & MAE $p$\\
      \midrule
      \multicolumn{3}{@{}l}{$10{,}000$ simulations, matched divisor}\\
      FCNN: Paste & $0.0008$ & $0.006$\\
      FCNN: CycleGAN & $0.0006$ & $0.006$\\
      FCNN: CycleGAN-simDIFF & $0.0004$ & $0.008$\\
      FCNN: OFF-guided DIFF & $0.0006$ & $0.008$\\
      CAEQ: Paste & $0.008$ & $0.074$\\
      CAEQ: CycleGAN & $0.416$ & $0.074$\\
      CAEQ: CycleGAN-simDIFF & $0.105$ & $0.008$\\
      CAEQ: Paste-simDIFF & $0.0004$ & $0.008$\\
      \midrule
      \multicolumn{3}{@{}l}{$100{,}000$ simulations, matched divisor}\\
      FCNN: OFF-guided DIFF & $0.0002$ & $0.002$\\
      CAEQ: CycleGAN-simDIFF & $1.000$ & $0.059$\\
      CAEQ: OFF-guided DIFF & $1.000$ & $0.984$\\
      \midrule
      \multicolumn{3}{@{}l}{$100{,}000$ simulations, companion protocol}\\
      FCNN: OFF-guided DIFF & $0.0004$ & $0.008$\\
      CAEQ: OFF-guided DIFF & $0.0006$ & $0.029$\\
      \bottomrule
  \end{tabular}}
\end{table}

\begin{table}[!htb]
  \floatconts
  {tab:outer}
  {\caption{Outer-content controls at $10{,}000$ simulations. Bold marks the slope closest to one and the lowest MAEs among controls for each model. The last two columns give Holm-adjusted Wilcoxon tests for GABA MAE against Simulation and CycleGAN, respectively. The signed difference is CycleGAN minus control. Table~\ref{tab:core} gives the baselines.}}
  {\setlength{\tabcolsep}{4pt}
    \begin{tabular}{@{}llccccc@{}}
      \toprule
      Model & Control & Slope & GABA MAE & $5$-met MAE & $p$ vs Sim. & CycleGAN $\Delta$ ($p$)\\
      \midrule
      FCNN & Texture-only & $0.480$ & $0.210$ & $0.1449$ & $0.084$ & $-0.0546$ ($0.008$)\\
      & Gaussian & $\mathbf{0.512}$ & $0.199$ & $\mathbf{0.1315}$ & $0.846$ & $-0.0438$ ($0.006$)\\
      & Smooth & $0.475$ & $\mathbf{0.190}$ & $0.1448$ & $0.826$ & $-0.0352$ ($0.016$)\\
      & Residual & $0.481$ & $0.201$ & $0.1377$ & $0.432$ & $-0.0461$ ($0.012$)\\
      \midrule
      CAEQ & Texture-only & $\mathbf{0.568}$ & $\mathbf{0.143}$ & $0.1540$ & $0.492$ & $-0.0164$ ($0.012$)\\
      & Gaussian & $0.532$ & $0.152$ & $\mathbf{0.1354}$ & $0.211$ & $-0.0255$ ($0.059$)\\
      & Smooth & $0.540$ & $0.151$ & $0.1506$ & $0.826$ & $-0.0244$ ($0.016$)\\
      & Residual & $0.553$ & $0.145$ & $0.1545$ & $0.275$ & $-0.0188$ ($0.098$)\\
      \bottomrule
  \end{tabular}}
\end{table}

CycleGAN lowered GABA MAE relative to Texture-only in nine of ten experiments for each quantifier. For CAEQ, Paste lowered experiment-weighted five-metabolite MAE from $0.1552$ to $0.1301$ (paired difference $-0.0250$), even as GABA error increased (Table~\ref{tab:core}). The constant predictor's experiment-weighted five-metabolite MAE of $0.1111$ was below the OFF-only values at $10{,}000$ simulations, but not below the $100{,}000$-simulation FCNN OFF-guided DIFF value of $0.105$.

\begin{table}[!htb]
  \floatconts
  {tab:secondary-gaba}
  {\caption{Paired GABA contrasts at matched input scale with $10{,}000$ simulations. Changes are first minus second, with pointwise \qty{95}{\percent} bootstrap intervals. Holm-adjusted $p$-values use bootstrap tests for slope and Wilcoxon tests for MAE\@.}}
  {\setlength{\tabcolsep}{3pt}
    \begin{tabular}{@{}>{\raggedright\arraybackslash}p{0.24\linewidth}lrlr@{}}
      \toprule
      & \multicolumn{2}{c}{GABA slope} & \multicolumn{2}{c}{GABA MAE}\\
      \cmidrule(lr){2-3}\cmidrule(lr){4-5}
      Model and contrast & Change [95\% CI] & $p$ & Change [95\% CI] & $p$\\
      \midrule
      FCNN: CycleGAN vs Paste & $+0.038$ \ci{0.016}{0.059} & $0.0014$ & $-0.0332$ \ci{-0.0536}{-0.0171} & $0.006$\\
      CAEQ: CycleGAN vs Paste & $+0.083$ \ci{0.038}{0.117} & $0.007$ & $-0.0314$ \ci{-0.0503}{-0.0120} & $0.059$\\
      CAEQ: CycleGAN-simDIFF vs CycleGAN & $+0.014$ \ci{-0.052}{0.088} & $0.693$ & $-0.0115$ \ci{-0.0248}{0.0020} & $0.084$\\
      FCNN: Texture-only vs Simulation & $+0.028$ \ci{0.001}{0.053} & $0.042$ & $+0.0126$ \ci{0.0018}{0.0227} & $0.084$\\
      FCNN: Shuffled vs unshuffled CycleGAN & $-0.044$ \ci{-0.070}{-0.015} & $0.012$ & $+0.0316$ \ci{0.0160}{0.0483} & $0.006$\\
      CAEQ: Shuffled vs unshuffled CycleGAN & $-0.065$ \ci{-0.101}{-0.023} & $0.009$ & $+0.0243$ \ci{0.0054}{0.0430} & $0.012$\\
      FCNN: Shuffled CycleGAN vs Simulation & $+0.037$ \ci{0.014}{0.065} & $0.006$ & $-0.0104$ \ci{-0.0223}{-0.0015} & $0.039$\\
      CAEQ: Shuffled CycleGAN vs Simulation & $-0.044$ \ci{-0.094}{0.0004} & $0.104$ & $+0.0118$ \ci{-0.0093}{0.0321} & $0.168$\\
      FCNN: OFF-guided DIFF vs CycleGAN & $+0.085$ \ci{0.045}{0.123} & $0.0006$ & $-0.0230$ \ci{-0.0406}{-0.0071} & $0.111$\\
      \bottomrule
  \end{tabular}}
\end{table}

\begin{table}[!htb]
  \floatconts
  {tab:simulation-controls}
  {\caption{Paired GABA contrasts for input width, simulated linewidth and training-set size. Changes are first minus second, with pointwise \qty{95}{\percent} bootstrap intervals. Holm-adjusted $p$-values use bootstrap tests for slope and Wilcoxon tests for MAE\@. A dash indicates no reported slope test.}}
  {\setlength{\tabcolsep}{3pt}
    \begin{tabular}{@{}>{\raggedright\arraybackslash}p{0.24\linewidth}lrlr@{}}
      \toprule
      & \multicolumn{2}{c}{GABA slope} & \multicolumn{2}{c}{GABA MAE}\\
      \cmidrule(lr){2-3}\cmidrule(lr){4-5}
      Model and contrast & Change [95\% CI] & $p$ & Change [95\% CI] & $p$\\
      \midrule
      \multicolumn{5}{@{}l}{Width and linewidth controls at $10{,}000$ simulations}\\
      CAEQ Simulation: W05 vs W10 & $-0.094$ \ci{-0.152}{-0.032} & $0.008$ & $+0.0335$ \ci{0.0142}{0.0523} & $0.023$\\
      CAEQ Paste: W05 vs W10 & $-0.125$ \ci{-0.199}{-0.053} & $0.002$ & $+0.0495$ \ci{0.0299}{0.0683} & $0.008$\\
      CAEQ Paste: W15 vs W10 & $+0.012$ \ci{-0.027}{0.053} & $0.606$ & $-0.0122$ \ci{-0.0233}{0.0001} & $0.029$\\
      CAEQ Paste: W20 vs W10 & $+0.015$ \ci{-0.014}{0.058} & $0.606$ & $-0.0118$ \ci{-0.0204}{-0.0025} & $0.029$\\
      FCNN Simulation: \qtyrange{1}{10}{\hertz} vs \qty{2}{\hertz} & $-0.024$ \ci{-0.065}{0.007} & $0.132$ & $+0.0208$ \ci{0.0005}{0.0430} & $0.160$\\
      CAEQ Simulation: \qtyrange{1}{10}{\hertz} vs \qty{2}{\hertz} & $-0.127$ \ci{-0.214}{-0.006} & $0.078$ & $+0.0303$ \ci{-0.0047}{0.0603} & $0.168$\\
      \midrule
      \multicolumn{5}{@{}l}{$100{,}000$ vs $10{,}000$ simulations at \qty{2}{\hertz}}\\
      FCNN: Simulation & $+0.022$ \ci{-0.005}{0.049} & -- & $+0.0086$ \ci{-0.0032}{0.0218} & $0.131$\\
      CAEQ: Simulation & $+0.029$ \ci{-0.042}{0.113} & -- & $-0.0062$ \ci{-0.0302}{0.0213} & $0.320$\\
      FCNN: OFF-guided DIFF & $+0.095$ \ci{0.065}{0.130} & -- & $-0.0135$ \ci{-0.0370}{0.0062} & $0.098$\\
      CAEQ: CycleGAN-simDIFF & $-0.015$ \ci{-0.042}{0.013} & -- & $-0.0051$ \ci{-0.0110}{0.0007} & $0.146$\\
      CAEQ: OFF-guided DIFF & $-0.021$ \ci{-0.080}{0.064} & -- & $-0.0045$ \ci{-0.0341}{0.0247} & $1.000$\\
      \bottomrule
  \end{tabular}}
\end{table}

\paragraph{Linewidth control.} We re-simulated the same $10{,}000$ rows at \qtyrange{1}{10}{\hertz}, retaining their composition, noise and divisor. Two rows stayed at \qty{2}{\hertz} after the reconstruction check. The resulting Simulation MAE and slope were $0.218$ and $0.428$ for FCNN and $0.169$ and $0.450$ for CAEQ (paired changes in Table~\ref{tab:simulation-controls}). FCNN CycleGAN remained below broadened Simulation by $0.0628$ \ci{-0.0939}{-0.0384} (Holm Wilcoxon $p=0.012$); the CAEQ contrast gave Holm Wilcoxon $p=0.059$. The $100{,}000$-row FCNN Simulation configuration had higher MAE than $10{,}000$-row FCNN CycleGAN by $0.0506$ (Holm Wilcoxon $p=0.006$).

\begin{table}[!htb]
  \floatconts
  {tab:lcmodel-gaba}
  {\caption{GABA MAE at $100{,}000$ simulations compared with the selected LCModel difference-spectrum fit using the FID-A basis (slope $0.554$, MAE $0.150$). Bold marks the lower listed MAE per model. Changes are model minus reference, with pointwise \qty{95}{\percent} paired bootstrap intervals and unadjusted exact Wilcoxon $p$-values. The count is the number of experiments with lower model MAE.}}
  {
    \begin{tabular}{@{}lcccc@{}}
      \toprule
      Configuration & MAE & Change [CI] & Count & $p$\\
      \midrule
      FCNN Simulation & $0.206$ & $+0.0554$ \ci{0.0326}{0.0794} & 0 & $0.002$\\
      FCNN OFF-guided DIFF & $\mathbf{0.119}$ & $-0.0317$ \ci{-0.0548}{-0.0097} & 8 & $0.037$\\
      CAEQ Simulation & $0.133$ & $-0.0174$ \ci{-0.0446}{0.0188} & 8 & $0.160$\\
      CAEQ CycleGAN-simDIFF & $\mathbf{0.110}$ & $-0.0403$ \ci{-0.0595}{-0.0198} & 8 & $0.010$\\
      \bottomrule
  \end{tabular}}
\end{table}

\begin{table}[!htb]
  \floatconts
  {tab:published-gaba}
  {\caption{GABA comparisons with selected published \qty{2}{\hertz} simulation-only checkpoints~\citep{ourbaseline2026}. Bold marks the reference slope closest to one and the lowest reference MAE. MAE differences are model minus reference, with pointwise \qty{95}{\percent} paired bootstrap intervals and Holm-adjusted Wilcoxon $p$-values. Inputs and training are not matched.}}
  {
    \begin{tabular}{@{}lcccc@{}}
      \toprule
      Published reference & Slope & MAE & MAE change [CI] & Holm $p$\\
      \midrule
      \multicolumn{5}{@{}l}{FCNN OFF-guided DIFF minus reference}\\
      FCNN & $0.485$ & $0.1795$ & $-0.0609$ \ci{-0.0945}{-0.0299} & $0.020$\\
      QNet-basis & $\mathbf{0.669}$ & $\mathbf{0.1344}$ & $-0.0159$ \ci{-0.0425}{0.0127} & $0.232$\\
      \midrule
      \multicolumn{5}{@{}l}{CAEQ CycleGAN-simDIFF minus reference}\\
      CAEQ & $0.488$ & $0.1776$ & $-0.0677$ \ci{-0.1076}{-0.0320} & $0.018$\\
      QNet-basis & $\mathbf{0.669}$ & $\mathbf{0.1344}$ & $-0.0245$ \ci{-0.0513}{0.0053} & $0.131$\\
      \bottomrule
  \end{tabular}}
\end{table}

\paragraph{Matched companion fits.} The retrained Simulation MAEs were $0.1791$ for FCNN and $0.1758$ for CAEQ, close to the published $0.1795$ and $0.1776$. All five tested augmentations lowered MAE relative to matched Simulation in eight or nine experiments (Holm Wilcoxon $p\leq0.0293$). In addition to OFF-guided DIFF (Table~\ref{tab:followup}), FCNN CycleGAN-simDIFF lowered MAE by $0.0235$; CAEQ CycleGAN and CycleGAN-simDIFF lowered it by $0.0295$ and $0.0319$.

\FloatBarrier
\section{Training and statistical details}
\label{sec:statistics}

\paragraph{Phantom experiments.} Table~\ref{tab:phantom-series} identifies the scan series used in the benchmark~\citep{ourbaseline2026}. E1--E4 used the Siemens work-in-progress MEGA-PRESS sequence; the other experiments used the University of Minnesota implementation. E1 and E2 contain neither Glu nor Gln, and E2 was prepared at low pH. E4's eight gels were scanned in four rounds at two sampling rates. E9 varied all five metabolites across seven gels, six scanned twice and one three times. Only E9 varied Glu and Gln independently, so the benchmark cannot establish their tracking or separation.

\begin{table}[!htb]
  \floatconts
  {tab:phantom-series}
  {\caption{Phantom experiments and scan series. Objects or states count distinct gels or liquid compositions within each experiment. Repeated scans contribute acquisitions, not additional experiments.}}
  {
    \begin{tabular}{@{}llrrrr@{}}
      \toprule
      Experiment & Medium & Objects/states & Acquisitions & Sampling (Hz) & Repetition (ms)\\
      \midrule
      E1 & Solution & 13 & 13 & 1,250 & 2,000\\
      E2 & Solution & 16 & 16 & 1,250 & 2,000\\
      E3 & Solution & 15 & 15 & 1,250 & 2,000\\
      E4 (E4a--d) & Gel & 8 & 32 & 1,250 / 2,000 & 2,000\\
      E6 & Solution & 10 & 10 & 2,000 & 2,000\\
      E7 & Solution & 16 & 16 & 2,000 & 3,000\\
      E8 & Gel & 8 & 8 & 2,000 & 3,000\\
      E9 (E9a/b) & Gel & 7 & 15 & 2,000 & 3,000\\
      E11 & Gel & 8 & 8 & 2,000 & 3,000\\
      E14 & Gel & 11 & 11 & 2,000 & 2,000\\
      \bottomrule
    \end{tabular}\par
    \smallskip
  E4a/c used \qty{1250}{\hertz}; E4b/d used \qty{2000}{\hertz}.\par}
\end{table}

\paragraph{Donor reconstruction and quality checks.} Big GABA reconstruction used water-reference coil combination, robust alignment and transient rejection, eddy-current correction, OFF/ON assignment, sub-spectrum alignment, creatine referencing and residual-water removal. Of $456$ acquisitions, $443$ were reconstructable. The $438$ retained donors met NAA linewidth \qty{<=10}{\hertz} and NAA signal-to-noise ratio $\geq50$ and passed dispersion sign, residual phase (within \qty{30}{\degree}) and peak-position checks.

\paragraph{Matched training.} Each core block uses $8{,}000$ training and $2{,}000$ validation simulations. The corresponding split in the $100{,}000$-simulation follow-up is $80{,}000/20{,}000$. Donors are grouped by site and subject before the $80/20$ split; both echo times of one subject stay together. The blocks contain $352/86$, $355/83$ and $352/86$ training/validation donors. Each construction has five quantifier fits per block, a batch size of $16$, and a cap of $200$ epochs with early stopping on simulated validation data. FCNN minimizes mean squared concentration error. CAEQ uses Huber losses with weights $1$ for spectral reconstruction and $0.1$ for concentration prediction. Each training concentration vector is divided by its sum; for evaluation, predictions and reference vectors are divided by their own maxima. The CAEQ clean reconstruction target is divided by its own full-band complex OFF maximum before any masking, independently of the augmented input.

\paragraph{Companion training.} We follow the companion protocol~\citep{ourbaseline2026} using real OFF/ON for FCNN and complex OFF/ON/DIFF for CAEQ\@. Inputs use their own complex OFF maximum to scale all channels. All $100{,}000$ simulations are used for training, without a validation split, with two quantifier seeds per block, shared initial weights and early stopping on training loss. Evaluation uses the same $144$ acquisitions and max-normalized error as the matched-divisor setup.

\paragraph{Contrast families.} Bootstrap draws use the same resampled experiments and blocks across configurations. For slope, we refit on the resampled experiments per fit before averaging. Holm families are separate for core OFF-only configurations, expanded simDIFF configurations, outside controls and widths. The $100{,}000$-row main families have one FCNN and three CAEQ contrasts per endpoint; the corresponding linewidth families have three and five. The label-correction families contain two contrasts each, and published companion comparisons group three per configuration. MAE comparisons with training-free references use unadjusted exact Wilcoxon tests.

\section{Label-preservation diagnostic}
\label{sec:label-preservation}

We projected the change from Simulation onto the row's five FID-A metabolite components with a cubic baseline. We estimated the components from clean targets by alternating least squares with frequency shift, zero-order phase and gain; the median relative fit residual was \qty{3.7}{\percent}. For label-corrected training, we multiplied each original label by one plus its projected relative change from the joint full-band fit and renormalized the vector to unit sum. We kept the original labels if the relative fit residual exceeded \qty{20}{\percent} or any corrected component was nonpositive ($298$--$353$ of $10{,}000$ rows per block). The input spectra and reconstruction targets were unchanged.

The median joint full-band NAA and GABA changes were \qty{+21.3}{\percent} and \qty{-1.6}{\percent} for Paste, \qty{+19.0}{\percent} and \qty{+0.5}{\percent} for CycleGAN, and \qty{+20.4}{\percent} and \qty{-4.1}{\percent} for CycleGAN-simDIFF\@. The diagnostic divides each region's energy in a given view by total OFF+ON basis energy for that metabolite. In OFF, only NAA (\qty{3.4}{\percent}) passes the \qty{2}{\percent} outer-band threshold for interpreting projected changes. Cr is just below it (\qty{1.98}{\percent}). Using the diagnostic's OFF energy alone as denominator gives about \qty{96.1}{\percent} retained Cr energy, close to the \qty{95.9}{\percent} on the resampled OFF basis in Figure~\ref{fig:constructions}. In joint OFF/ON, Cr, Gln, Glu and NAA pass the threshold (\qty{3.9}{\percent}, \qty{3.6}{\percent}, \qty{3.0}{\percent} and \qty{5.1}{\percent}). GABA passes in no outer-band view. The projection measures metabolite-shaped changes, not physical concentrations in generated signal.

With label correction, the FCNN slope was $0.475$ \ci{0.374}{0.587}, a change of $-0.059$ from CycleGAN with inherited labels (Holm bootstrap $p=0.014$). The difference from Simulation was $+0.023$ \ci{-0.0001}{0.058} (Holm bootstrap $p=0.052$). The corrected FCNN and CAEQ MAEs were below Simulation in ten and nine experiments, respectively (Holm Wilcoxon $p=0.004$ and $0.039$).

We also retrained the OFF generator with either a penalty on low-pass changes outside W10 or a penalty on the projection of those changes onto the simulated metabolite span. A simulation-only pilot tested weights $0.1$, $1$, $10$ and $100$. None met the target of less than \qty{1}{\percent} absolute median shift in both NAA and GABA; the best compromise weights were $100$ and $0.1$, respectively. These reduced the median NAA shift to \qty{17.0}{\percent} and \qty{16.5}{\percent}. The low-pass variant no longer showed a GABA MAE benefit in either quantifier, and the projection variant did not show one in CAEQ\@.

At $10{,}000$ simulations, the second OFF-only CycleGAN generator seed changed GABA MAE by $-0.0019$ for FCNN and $-0.0021$ for CAEQ relative to the first seed (pointwise \qty{95}{\percent} CIs \ci{-0.0082}{0.0054} and \ci{-0.0079}{0.0054}). Slope changes were $-0.004$ and $+0.001$, respectively (\ci{-0.022}{0.012} and \ci{-0.014}{0.019}).

\section{Selected \texorpdfstring{$100{,}000$}{100,000}-row and in vivo follow-up}
\label{sec:followup}

\paragraph{CAEQ selection at \texorpdfstring{$10{,}000$}{10,000} simulations.} Joint had the lowest GABA MAE before tie-breaking ($0.11488$ versus $0.11502$ for CycleGAN-simDIFF). The difference was within the $0.001$ tolerance, so the simpler CycleGAN-simDIFF was selected for MAE\@. OFF-guided DIFF had the CAEQ slope closest to one ($0.631$) and was selected for that endpoint. Neither Joint nor OFF-guided DIFF showed a clear MAE or slope advantage over CycleGAN-simDIFF.

\paragraph{Influence of E2.} In Figure~\ref{fig:experiment-deltas}(a), CAEQ CycleGAN-simDIFF had a median experiment MAE difference of $-0.017$ from matched Simulation. The mean experiment difference was $-0.013$ with E2 omitted.

\paragraph{Selection sensitivity.} For each of $252$ five-of-ten experiment splits, we selected by $10{,}000$-row GABA MAE on one half and scored the chosen configuration against Simulation on the other. FCNN chose OFF-guided DIFF in $236$ splits and Bounded residual in $16$. CAEQ chose CycleGAN-simDIFF in $104$, Joint in $84$, OFF-guided DIFF in $60$ and OFF-only CycleGAN in four. The split-selected configuration lowered held-out MAE for FCNN in every split (median difference $-0.063$, range $-0.094$ to $-0.035$) and for CAEQ in \qty{85}{\percent} (median $-0.018$). That configuration had also been trained at $100{,}000$ rows in $236/252$ FCNN splits and $164/252$ CAEQ splits. In those subsets the corresponding improvements held in all FCNN splits (median $-0.086$) and \qty{84}{\percent} of CAEQ splits (median $-0.015$). Separately, the fixed configurations chosen on the full benchmark lowered MAE in all held-out halves at $100{,}000$ rows (medians $-0.087$ and $-0.023$). Neither check provides independent validation or tests slope-based selection.

\paragraph{Broader linewidth at \texorpdfstring{$100{,}000$}{100,000} rows.} The broader training set used linewidths from \qtyrange{1}{10}{\hertz}; the median NAA linewidth, measured as the full width at half maximum of the magnitude peak, was \qty{4.63}{\hertz} in the phantom inputs and \qty{8.63}{\hertz} in a subsample from this training distribution. FCNN Simulation lowered MAE by $0.0406$ against its \qty{2}{\hertz} counterpart (Holm Wilcoxon $p=0.018$). FCNN OFF-guided DIFF did not lower MAE ($0.119$ to $0.125$), but increased slope from $0.713$ to $0.835$ (Holm bootstrap $p=0.0012$). CAEQ CycleGAN-simDIFF also increased slope (from $0.598$ to $0.789$, Holm bootstrap $p=0.0010$), while its MAE rose from $0.110$ to $0.257$. The broad-line CAEQ OFF-guided DIFF MAE was $0.308$. Both augmented CAEQ MAEs exceeded the constant's $0.237$ as point estimates, and both were higher than broad-line Simulation ($0.190$, Holm Wilcoxon $p=0.020$ each).

\paragraph{In vivo comparison.} We applied the selected $100{,}000$-row, \qty{2}{\hertz} models to the held-out \qty{68}{\milli\second} Big GABA validation donors within each block. We used the matched-divisor rule in Section~\ref{sec:matched-scaling}, drawing one factor per acquisition per block. The $135$ block-level entries represented $109$ unique acquisitions. We averaged repeated held-out predictions within each acquisition and used the same acquisitions passing quality checks with finite ratios for both methods. For GE ($28$ pairs), Philips ($47$) and Siemens ($25$), the FCNN OFF-guided DIFF median GABA/Cr ratios were $0.370$, $0.250$ and $0.200$, compared with $0.350$, $0.252$ and $0.213$ for LCModel. The corresponding within-vendor correlations were $-0.15$, $0.11$ and $0.27$. These acquisitions have no ground-truth concentrations.

\section{Reproducibility and provenance}
\label{sec:reproducibility}

The Big GABA reconstruction code is archived in the LCModel baseline release~\citep{mrsmegapresslcmodel}. The results archive~\citep{resultsmrsgen} includes run records, per-fit predictions and errors, analyses, generators, and logs. \path{MANIFEST.csv} maps manuscript results to run folders. \path{FILES.csv} gives file hashes and storage status. The archive stores $687$ quantifier checkpoints (about 201 GB); the remaining checkpoints and training banks are indexed but not stored. Hardware and software are recorded in \path{environment/}. Run receipts and analysis summaries record outputs, inputs, code hashes and Holm families. The contrast tables use the archived paired contrasts, Wilcoxon tests and slope analyses; LCModel contrasts use \path{references.csv}.

\end{document}